\documentclass[aps,prl,reprint,amsmath,amssymb,nofootinbib]{revtex4-2}
\usepackage{graphicx}
\usepackage[hidelinks]{hyperref}
\begin{document}
\lefthyphenmin=3
\righthyphenmin=3
\emergencystretch=1em
\setlength{\dbltextfloatsep}{6pt}
\setlength{\abovedisplayskip}{6pt}
\setlength{\belowdisplayskip}{6pt}
\title{Evidence for a Hierarchy of Gravitational Deficits in Milky Way Dwarf Spheroidals}

\author{Zhicheng He}
\email{zcho@ustc.edu.cn}
\affiliation{Department of Astronomy, University of Science and Technology of China, Hefei, Anhui 230026, China}
\affiliation{School of Astronomy and Space Science, University of Science and Technology of China, Hefei 230026, China}

\author{Huiyuan Wang}
\affiliation{Department of Astronomy, University of Science and Technology of China, Hefei, Anhui 230026, China}
\affiliation{School of Astronomy and Space Science, University of Science and Technology of China, Hefei 230026, China}

\author{Enci Wang}
\affiliation{Department of Astronomy, University of Science and Technology of China, Hefei, Anhui 230026, China}
\affiliation{School of Astronomy and Space Science, University of Science and Technology of China, Hefei 230026, China}

\author{Yu Rong}
\affiliation{Department of Astronomy, University of Science and Technology of China, Hefei, Anhui 230026, China}
\affiliation{School of Astronomy and Space Science, University of Science and Technology of China, Hefei 230026, China}

\begin{abstract}
The most massive satellite halos in collisionless cold dark matter (CDM) simulations are systematically denser than inferred from stellar kinematics of Milky Way dwarf spheroidal galaxies, giving rise to the too-big-to-fail problem. Whether this discrepancy follows a universal relation with baryonic structure remains unclear.
We match nine Milky Way dwarf spheroidals by luminosity to Via Lactea II subhalos ranked by present-day maximum circular speed. The simulated subhalos have already undergone collisionless tidal evolution. Under this rank-matching scheme, the fractional deficit in nonstellar acceleration at the half-light radius rises from 29\% to 59\% below a mean stellar density of $2.2\times10^{-3}\,M_\odot\,{\rm pc}^{-3}$. The deficit also rises from 25\% to 57\% above a three-dimensional half-light radius of 330 pc. Fits with two thresholds recover both scales when we include Antlia II and Crater II and reveal a possible second transition at a half-light radius of $\sim1.08$ kpc, beyond which the combined deficit reaches 90--93\%. The observed deficits cluster into distinct levels, favoring a stepwise rather than a smooth dependence on stellar structure. These characteristic scales provide empirical constraints on how baryonic structure and dark matter dynamics shape the too-big-to-fail discrepancy in the Milky Way.
\end{abstract}
\maketitle

In collisionless cold dark matter (CDM) simulations, many massive subhalos enclose more mass within the stellar half-light radius than the kinematics of bright Milky Way satellites allow \cite{bbk,bbk2,review}. This discrepancy, known as the too-big-to-fail problem, is usually expressed through the number of dense subhalos that cannot host any of the observed dwarfs. The related missing-satellites problem concerns galaxy counts \cite{kly,moore} and survey completeness \cite{toll,newt,simon}. We focus on internal gravity in detected Milky Way satellites. Related discrepancies extend to the Local Group \cite{local}.

Motivated by the observed link between stellar structure and enclosed dark matter mass \cite{hwr}, we ask whether the acceleration discrepancy depends on the mean stellar density within each satellite's half-light radius. Stellar kinematics tightly constrain the enclosed mass at this radius \cite{wolf}. We compare the acceleration in excess of stellar gravity with that of a subhalo matched by rank in the present-day Via Lactea II catalog. The simulated mass profiles at $z=0$ already reflect tidal stripping by the collisionless host. We call the fractional shortfall relative to this tidally evolved reference the gravitational deficit. It measures a difference between two systems and cannot by itself determine how much mass an individual satellite has lost since infall.

We first measure the relation in nine dwarf spheroidals and then test its extrapolation to two satellites with half-light radii above a kiloparsec.

\begin{figure*}[t]
\centering\includegraphics[width=.90\textwidth]{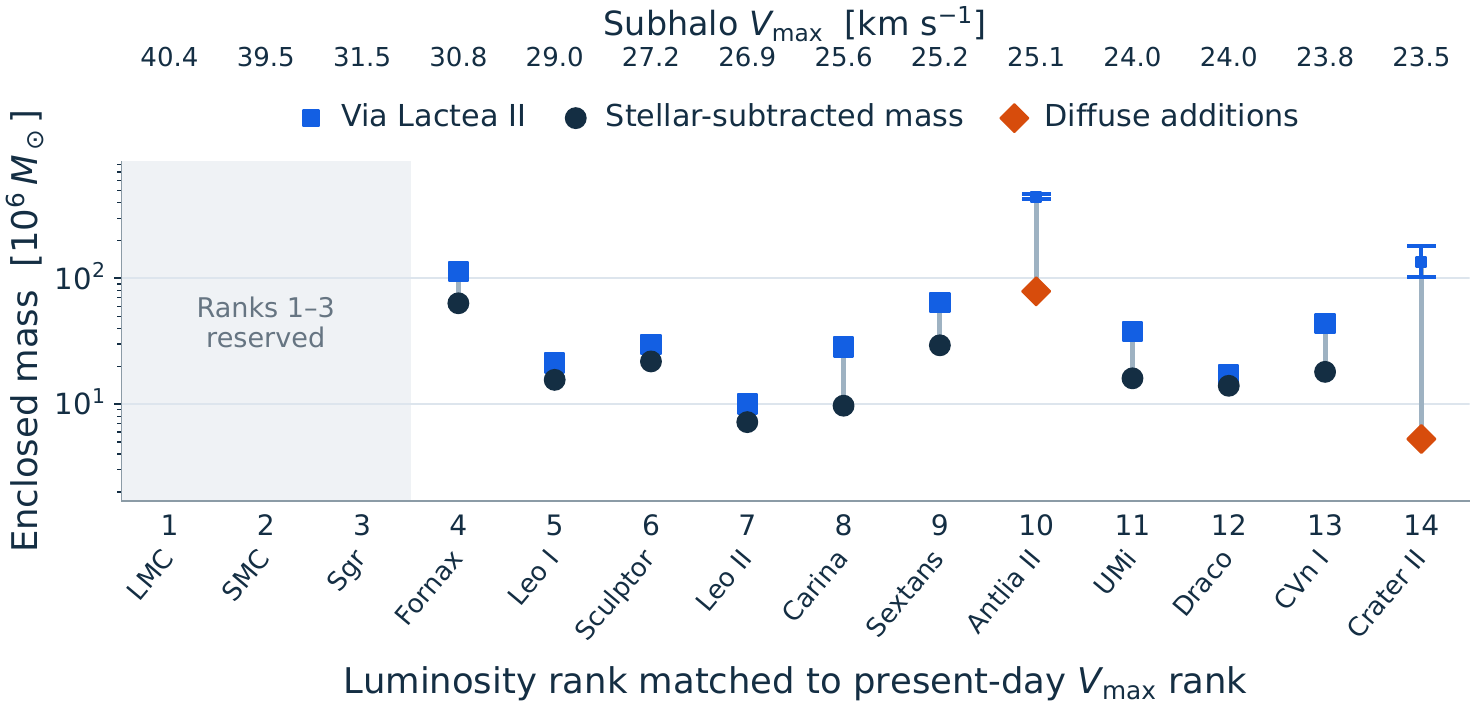}
\caption{Luminosity matching for the primary sample (dark circles) and the extension (orange diamonds). The upper axis gives the maximum circular speed of each simulated subhalo today. The lower axis gives the satellite of corresponding luminosity rank. Each vertical segment compares the reference mass (square) with the dynamical mass after stellar subtraction (circle or diamond) inside the \emph{same} three-dimensional half-light radius. For ranks 10 and 14 the blue caps bound the reference mass and the small square marks its geometric midpoint. The length of each segment on the logarithmic scale is $-\log_{10}F$. Antlia II fills rank 10 and Crater II extends the sequence to rank 14. The three shaded ranks are excluded from the fits.}\label{rankfig}
\end{figure*}

\textit{Matching galaxies to simulated subhalos.---}We rank 8307 Via Lactea II subhalos within 300 kpc of the host center by decreasing present-day $V_{\max}$ \cite{vl,cat}. We match this list to the Milky Way satellites in order of decreasing $V$-band luminosity \cite{zhao}. The Magellanic Clouds and Sagittarius occupy the first three ranks. The nine dwarf spheroidals compiled by Folsom et al.~\cite{folsom} occupy ranks 4--9 and 11--13. We retain these ranks in the primary analysis. Adding Antlia II and Crater II completes ranks 4--14 without changing any of the original assignments (Fig.~\ref{rankfig}). We place Antlia II ahead of Ursa Minor following their order in Ref.~\cite{zhao}, where their tabulated luminosities are equal. All eleven lie beyond 70 kpc from the Galactic center today.

Satellite luminosities vary at fixed halo mass, and stripping can reduce $V_{\max}$ after most stars have formed \cite{scatter,pena,err}. The assigned halo thus defines a reference for each dwarf.

\textit{Measuring the deficit.---}We adopt the circularized three-dimensional half-light radii $r$, stellar masses $M_\star$, and dynamical masses $M_{1/2}^{\rm dyn}$ of Ref.~\cite{folsom} for the nine galaxies. These incorporate photometry from Ref.~\cite{munoz}, a stellar mass-to-light ratio of $1.2\,M_\odot/L_\odot$ with 0.16 dex additional uncertainty \cite{woo}, and a correction for flattening \cite{sanders}. Stellar kinematics constrain the enclosed mass near this radius with relatively weak sensitivity to velocity anisotropy \cite{mc,walker,wolf}.

We assume stellar mass follows light and neglect gas inside $r$ in view of H\,{\sc i} limits \cite{hi}. Writing $r=r_{1/2}$, we define the retained fraction $F$, fractional deficit $S$, and mean enclosed stellar density by
\begin{equation}
 F=\frac{M_{1/2}^{\rm dyn}-M_\star/2}{M_{\rm ref}(<r)},\quad
 S=1-F,\quad \rho_\star=\frac{3M_\star}{8\pi r^3}.
 \label{ratio}
\end{equation}
For spherical monopoles the factor $G/r^2$ cancels. Thus $S$ refers to the satellite's internal acceleration after stellar subtraction. No measurement of the Milky Way's acceleration enters Eq.~(\ref{ratio}), and $S$ need not equal the fraction of mass lost by an individual halo.

\begin{figure*}[t]
\centering\includegraphics[width=.90\textwidth]{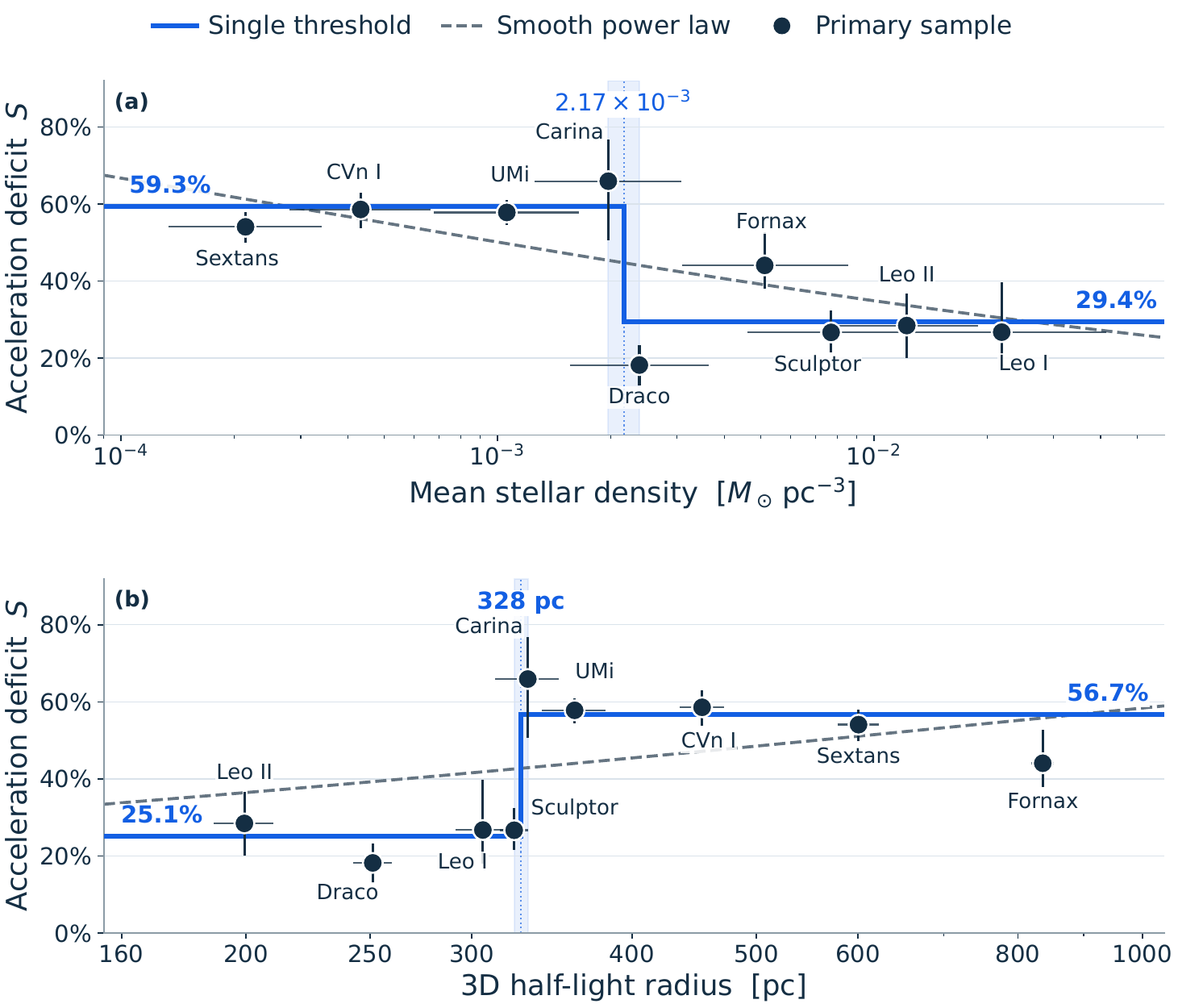}
\caption{Primary sample of nine Milky Way dwarf spheroidals. The same acceleration deficits are ordered by (a) enclosed stellar density and (b) three-dimensional half-light radius. The blue curve in each panel fits one threshold. Vertical shading spans all equivalent cut locations for the central measurements, with a dotted line at the geometric midpoint. The dashed curve fits Eq.~(\ref{smooth}). Bars show approximate marginal measurement uncertainties at fixed rank. Fornax, the largest galaxy in this sample, lies on the dense side of the first division.}\label{fig}
\end{figure*}

\textit{Reconstructing the reference mass.---}For the nine dwarfs we use both aperture masses provided by the simulation,
\begin{equation}
 M_{\rm ref}=M_{300}(r/300\,{\rm pc})^\alpha,\qquad
 \alpha=\log_2(M_{600}/M_{300}).
 \label{aperture}
\end{equation}
This interpolates between 300 and 600 pc and extrapolates for Leo II, Draco, Fornax, and marginally Sextans. All nine reference masses exceed the stellar-subtracted dynamical estimates (Fig.~\ref{rankfig}). The difference is smallest in fractional terms for Draco and largest for Carina.

\begin{table}[t]
\caption{Rank $j$, radius in pc, density in $10^{-3}M_\odot\,{\rm pc}^{-3}$, and deficits in percent. Intervals follow from Eq.~(\ref{limits}) at fixed rank and measured inputs. The first nine rows are split at the fitted density threshold. The last two form the extension.}\label{objects}
\begin{ruledtabular}
\begin{tabular}{lrrrr}
Satellite&$j$&$r$&$\rho_\star$&$S$\\\hline
Leo I&5&306.1&21.8&26.7\\
Leo II&7&199.5&12.2&28.4\\
Sculptor&6&323.8&7.69&26.7\\
Fornax&4&836.3&5.13&44.1\\
Draco&12&251.2&2.38&18.2\\
\hline
Carina&8&331.8&1.97&65.9\\
UMi&11&360.9&1.06&57.8\\
CVn I&13&453.7&0.433&58.6\\
Sextans&9&600.8&0.214&54.1\\
\hline
Crater II&14&1405.6&0.00825&94.8--97.1\\
Antlia II&10&3172.4&0.00299&81.6--83.1\\
\end{tabular}
\end{ruledtabular}
\end{table}

\textit{A characteristic stellar density.---}We rank the nine galaxies in the primary sample by $x=\rho_\star$ and evaluate every division with at least two galaxies on each side. We minimize
\begin{equation}
 W=\sum_a\sum_{i\in a}(y_i-\bar y_a)^2,\qquad
 y_i=\log_{10}F_i,\quad S_a=1-10^{\bar y_a}.
\end{equation}
This gives each galaxy equal weight and compares fractional changes in the retained acceleration. Group means are free to rise or fall. We report the geometric midpoint between adjacent measurements as a representative cut. For comparison, we fit the smooth relation
\begin{equation}
 F(x)=[1+A(x/x_0)^b]^{-3},\quad A>0,
 \label{smooth}
\end{equation}
where $x_0$ is the sample median. This gives a free power law in $F^{-1/3}-1$ and keeps the predicted deficit between zero and unity. For density we find $A=0.214$ and $b=-0.230$. The rms residual in $y$ is 0.099 dex, compared with 0.052 dex for the threshold fit, which has one additional parameter.

The distinction between the groups is visible in the individual galaxies (Table~\ref{objects}). Every one of the four diffuse systems has a larger deficit (54--66\%) than any of the five denser systems (18--44\%). Carina and Draco bracket the optimal cut at $(1.97$--$2.38)\times10^{-3}\,M_\odot\,{\rm pc}^{-3}$ [Fig.~\ref{fig}(a)]. Their densities differ by only 21\%, yet their deficits differ by 48 percentage points. At the representative cut $\rho_c=2.17\times10^{-3}\,M_\odot\,{\rm pc}^{-3}$ the fitted group deficits are
\begin{equation}
 S_{\rm L}=0.593,\qquad S_{\rm H}=0.294 .
\end{equation}
Thus the low-density group retains 58\% as much of its reference acceleration as the high-density group.

\begin{figure*}[t]
\centering\includegraphics[width=.90\textwidth]{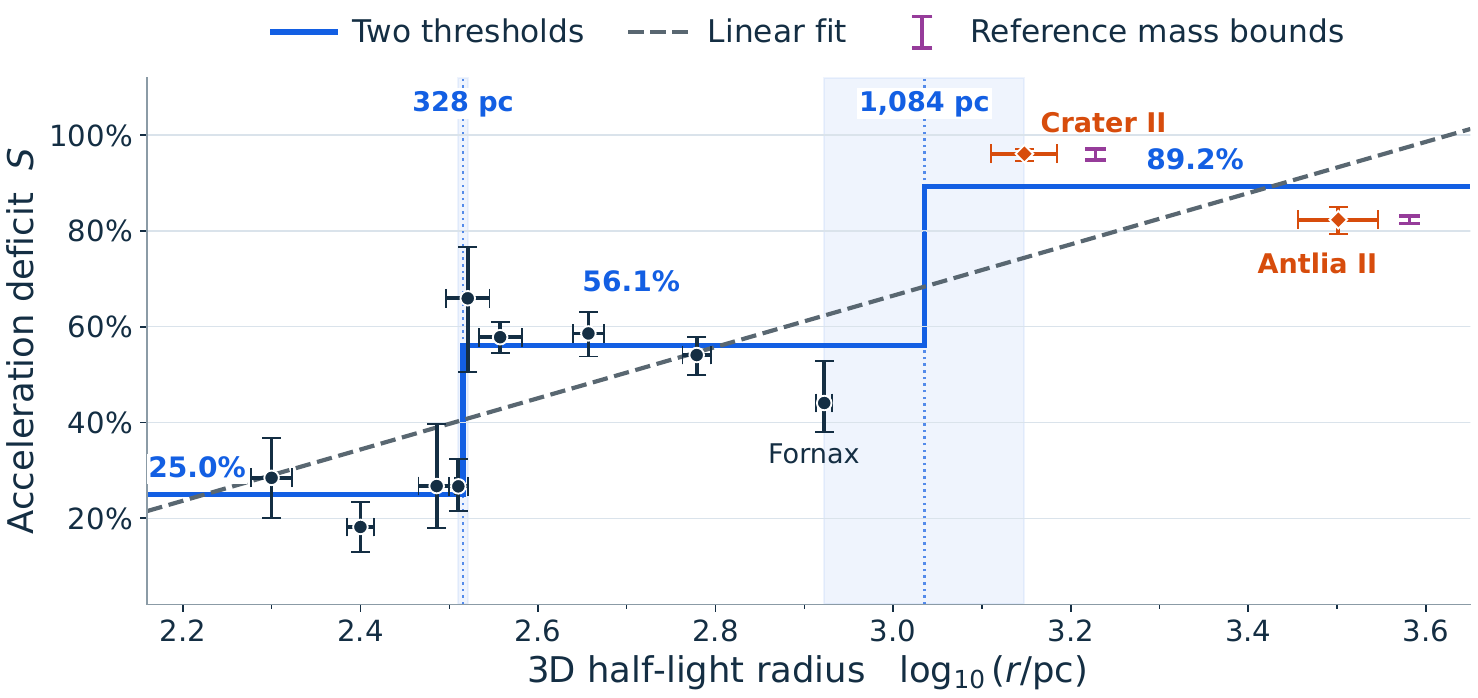}
\caption{Direct fits to the acceleration deficit $S$ for all eleven galaxies. The line and the two-threshold fit minimize squared residuals in $S$ with equal weights. Labels show arithmetic means of $S$. The primary fits in Fig.~\ref{fig} and Table~\ref{tests} use $\log_{10}F$. Bars centered on each point span the 16th--84th percentiles of measurement draws in log radius and deficit. For the two orange diamonds the reference mass is held at $\sqrt{LU}$ for these draws. Purple bars, offset to the right for visibility, separately show the bounds from Eq.~(\ref{limits}) at fixed measured inputs. Shading spans equivalent cut locations.}\label{extension}
\end{figure*}

\textit{Can size alone account for the separation?---}With $x=r$, we repeat the same step search in $\log_{10}(r/{\rm pc})$ with all nine pairings unchanged [Fig.~\ref{fig}(b)]. Sculptor (323.8 pc) and Carina (331.8 pc) bracket the best cut. At their geometric midpoint, 328 pc, the fitted deficits are 25.1\% for smaller systems and 56.7\% for larger ones. The rms residual is 0.054 dex, close to 0.052 dex for stellar density. The leave-one-out rms error is slightly smaller for radius (0.147 versus 0.155 dex).

Fornax is the only galaxy that changes groups. Its large stellar mass places it above the density cut despite its large radius. Its measured deficit of 44\% falls between the two predictions. This near-degeneracy matters because $r$ enters both $\rho_\star$ and the mass ratio in Eq.~(\ref{ratio}). These two orderings therefore provide related evidence for a structural dependence.

\textit{How unusual is the ordering?---}Under the null hypothesis that the $y_i$ are exchangeable across the fixed structural measurements, we permute their labels and repeat the full cut search. For a joint test we keep the smaller $W$ across both orderings for every permutation, preserving the association between radius and density. With one cut in the original nine, 5760 of $9!=362\,880$ permutations fit at least as well in density ($p=0.0159$). The radius search alone gives $p=0.0286$. Searching both variables gives $p=0.0317$. These probabilities test for an association with structure. A continuous trend can also produce a small value.

\textit{Stability of the density threshold.---}We omit each satellite in turn and refit both models at fixed pairings. All nine optimal intervals contain the full-sample threshold. Seven are unchanged. The step gives a lower rms than the power law on every eight-object training set. Without Fornax the gap grows to 34 percentage points (59.3\% versus 25.1\%).

We predict the deficit of each omitted satellite using the geometric midpoint of the fitted interval. For Carina and Draco, the wider intervals shift the midpoint across the omitted galaxy's density. These two cases account for 90\% of the squared prediction error of the step. The predictive rms is 0.155 dex for the step and 0.125 dex for the power law.

\textit{Extension to Antlia II and Crater II.---}Fornax, the largest satellite in the primary sample, has a three-dimensional half-light radius of 836 pc. Crater II and Antlia II extend the comparison to 1.41 and 3.17 kpc, respectively. Do these galaxies follow the $56.7\%$ plateau above 328 pc (Fig.~\ref{extension})?

For Antlia II and Crater II we use the Local Volume Database \cite{lvdb} and the velocity dispersions of Ji et al.~\cite{ji}. We convert the circularized projected radius $R_e$ to $r=4R_e/3$ and use the same mass-to-light ratio with $M_{V,\odot}=4.83$. For $M_V=-9.73$ and $-8.18$, the respective dispersions of 5.98 and $2.34\,{\rm km\,s^{-1}}$ give $M_{1/2}^{\rm dyn}=3r\sigma_{\rm los}^2/G$ \cite{wolf}. This estimator assumes approximate dynamical equilibrium.

Their radii lie well outside the simulated apertures. Extending Eq.~(\ref{aperture}) to 3.17 and 1.41 kpc would exceed the exact circular-speed bound $M(<r)\le rV_{\max}^2/G$ by factors of 2.53 and 1.43, respectively. Both estimates would also exceed the cataloged tidal mass.

Both radii exceed $r_{\max}$, the radius of peak circular speed, and lie inside the assigned tidal radii. Since enclosed mass cannot decrease and circular speed cannot exceed $V_{\max}$,
\begin{equation}
 L\equiv\frac{r_{\max}V_{\max}^2}{G}\le M_{\rm ref}(<r)\le\frac{r V_{\max}^2}{G}\equiv U.
 \label{limits}
\end{equation}
For the assigned halos, $(r_{\max}/{\rm kpc},V_{\max}/{\rm km\,s^{-1}})$ equals $(2.912,25.11)$ and $(0.794,23.49)$, respectively. The resulting mass intervals are $(4.27$--$4.65)\times10^8\,M_\odot$ and $(1.02$--$1.80)\times10^8\,M_\odot$. No density law enters these bounds.
At fixed measured inputs write $D=M_{1/2}^{\rm dyn}-M_\star/2$. For $D>0$ the deficit lies between $1-D/L$ and $1-D/U$. We retain these limits throughout. For fits requiring a single value we use $\sqrt{LU}$, the midpoint in log mass, and repeat the fits at all four endpoint combinations. This convention assigns no probability distribution within the intervals.

\textit{Does the outer plateau persist?---}Even the lower limits on the deficits of Antlia II and Crater II, $81.6\%$ and $94.8\%$, exceed the entire range in the primary sample. The smooth radius fit to the nine galaxies predicts $74.4\%$ and $63.3\%$, respectively. The corresponding density fit predicts $87.4\%$ and $82.5\%$. Both extrapolations predict the larger deficit for Antlia II, whereas Crater II shows the larger deficit at the adopted ranks.

\textit{Direct comparison in the plotted coordinates.---}For Fig.~\ref{extension} we fit all eleven galaxies with equal weight in $S$, taking the geometric midpoint masses for the two additions. The best-fitting line is
\begin{equation}
 S=0.5353\log_{10}(r/{\rm pc})-0.9413 .
\end{equation}
Repeating the two-cut search in $S$ gives the same divisions at 328 and 1084 pc. The arithmetic mean deficits are 25.0\%, 56.1\%, and 89.2\%. The rms residual drops from 15.0 percentage points for the line to 6.1 for the two-cut fit. Refitting each model after each omission yields similar leave-one-out errors (19.0 and 19.4 percentage points, respectively). The more flexible fit describes the measured sample better, with no gain in predictive accuracy in this test.

\textit{Extension of the primary fit.---}We return to the primary $\log_{10}F$ criterion. When we allow only one cut in eleven objects, the best cut isolates the diffuse pair along either axis. Allowing two cuts, with at least two objects in each group, recovers the original density and radius divisions and all four primary levels. The combined deficit of the additions is
\begin{equation}
 0.902\leq 1-\sqrt{F_{\rm Ant}F_{\rm Cra}}\leq 0.930 .
\end{equation}
This interval bounds the deficit computed from the geometric mean of $F$ at fixed measured inputs. Figure~\ref{extension} instead reports the arithmetic mean of $S$ (89.2\%) at the midpoint masses. The individual retained fractions differ by a factor of 4.5 at the log midpoints. Their separation accounts for 90\% of the residual sum of squares in the density fit. A common level for this pair is consequently a much coarser description than either primary level.

The second radius cut can fall anywhere between Fornax (836 pc) and Crater II (1406 pc) without changing the fit. Figure~\ref{extension} places it at the geometric midpoint of 1084 pc. The corresponding density gap between Crater II and Sextans spans a factor of 26, from $8.25\times10^{-6}$ to $2.14\times10^{-4}\,M_\odot\,{\rm pc}^{-3}$, with a geometric midpoint of $4.20\times10^{-5}\,M_\odot\,{\rm pc}^{-3}$. By contrast, the first density interval spans a factor of only 1.21.

\textit{Why the partitions persist.---}For the $\log_{10}F$ fits, the optimum grouping is unchanged throughout both mass intervals. In either ordering the two diffuse satellites occupy adjacent positions at one end. The two-member minimum keeps them together in every trial partition. Joining them to $m$ other objects adds a between-group term $2m(\bar y_{\rm pair}-\bar y_m)^2/(2+m)$ to the sum of the two within-group residuals. The pair mean is always below every other $y_i$. The penalty for merging is therefore smallest at the two lower mass limits. Since exhaustive search already favors isolating the pair there, increasing either mass preserves the partition. This argument holds for the observed ordering and fixed ranks.

\begin{table}[t]
\caption{Root-mean-square errors in $\log_{10}F$ (dex) for eleven galaxies. Each entry gives the fitted error followed by the leave-one-out prediction error. Mid uses $\sqrt{LU}$ for each addition. $L$ and $U$ use both lower or both upper masses.}\label{tests}
\begin{ruledtabular}
\begin{tabular}{llccc}
Mass & Axis & Smooth & One cut & Two cuts \\\hline
Mid &$\rho_\star$&0.205 / 0.388&0.183 / 0.317&0.148 / 0.298\\
$L$ &$\rho_\star$&0.181 / 0.334&0.166 / 0.283&0.127 / 0.267\\
$U$ &$\rho_\star$&0.229 / 0.442&0.201 / 0.351&0.169 / 0.330\\
Mid &$r$&0.268 / 0.624&0.183 / 0.325&0.148 / 0.305\\
$L$ &$r$&0.240 / 0.533&0.166 / 0.292&0.127 / 0.274\\
$U$ &$r$&0.297 / 0.721&0.201 / 0.360&0.170 / 0.338\\

\end{tabular}
\end{ruledtabular}
\end{table}

\textit{How well does a second cut predict the data?---}At the log midpoints the two-cut fit lowers the leave-one-out error by about 0.02 dex relative to one cut along either axis (Table~\ref{tests}). After each omission, we repeat the search and use the midpoint of each fitted gap for prediction. Withholding either diffuse galaxy forces another object into the outer group. Requiring three objects per group moves the second division to $3.05\times10^{-4}\,M_\odot\,{\rm pc}^{-3}$ or 709 pc, leaving the first division intact.

For two cuts in eleven galaxies at the log midpoints, the permutation counts out of $11!=39\,916\,800$ are 34\,560 for density, 64\,512 for radius, and 69\,120 for the joint search ($p=0.00173$). All four endpoint combinations give the same counts. The test measures structural ordering under random assignment. It cannot distinguish one cut from two or exclude smooth evolution. The sample extension and model choices were exploratory. A shared radius dependence can also produce correlations, so these probabilities require calibration against simulated satellite populations for a test of CDM.

\textit{Measurement errors.---}We propagate the common radius dependence of $\rho_\star$, $M_{1/2}^{\rm dyn}$, and $M_{\rm ref}$ \cite{kelly}. In 60\,000 realizations at fixed rank we draw lognormal radii and stellar masses. For the nine we scale dynamical mass linearly with the drawn radius and draw an independent log mass residual after subtracting the radius contribution from the quoted log mass variance. For the additions we draw dispersions using the quoted upper and lower errors on either side of the central value. For the membership test alone we use the upper deficit limit for the two additions, $1-D/U$, which remains valid even if a drawn radius falls below $r_{\max}$. Figure~\ref{extension} shows measurement errors at fixed midpoint masses. We neglect other distance covariances. Of 59\,940 realizations with positive $F$ throughout, over $99.8\%$ isolate the diffuse pair in each ordering. Only 51\% (density) and 54\% (size) reproduce all eleven assignments. The narrow inner gaps describe the spacing of central values, not the precision of the underlying physical scales.

\textit{Which assumptions matter?---}Using uniform database inputs \cite{lvdb} for all eleven at the same ranks moves the first density cut to $2.67\times10^{-3}\,M_\odot\,{\rm pc}^{-3}$ and the first radius cut to 315 pc. The density levels become $32.0\%$, $51.6\%$, and $91.7\%$ at the log midpoints. Halo assignment poses a more fundamental uncertainty. Exchanging the tied ranks of Antlia II and Ursa Minor puts the 3.17 kpc aperture of Antlia II outside the alternative halo's 3.00 kpc tidal radius. Counting only the cataloged tidal mass ($1.83\times10^8\,M_\odot$) would then give a deficit of about $57\%$. The same exchange changes the reference mass for Ursa Minor in the primary sample. All permutation probabilities are conditional on the adopted ranking. Direct aperture measurements across simulated hosts \cite{aq,elvis}, with scatter in luminosity at fixed halo properties, can quantify how often such assignments occur.

\textit{How much does the aperture matter?---}A simple derivative isolates the role of the shared radius. Write $\eta=M_\star/(2M_{1/2}^{\rm dyn})$ and $\alpha_{\rm ref}=d\ln M_{\rm ref}/d\ln r$. At fixed dispersion, stellar mass, and reference halo, the half-light estimator gives
\begin{equation}
 \frac{\partial\ln F}{\partial\ln r}
 =\frac{1}{1-\eta}-\alpha_{\rm ref},\qquad
 \frac{\partial\ln\rho_\star}{\partial\ln r}=-3.
\end{equation}
In the stellar-poor limit a rising circular-speed curve has $\alpha_{\rm ref}>1$. Increasing the adopted radius then moves a galaxy toward both lower density and larger deficit. Near $r_{\max}$ the slope approaches unity and this effect weakens. Antlia II is particularly informative because its half-light radius is close to the assigned $r_{\max}=2.91$ kpc. Its large deficit follows directly from comparing $\sqrt{3}\sigma_{\rm los}\simeq10.4\,{\rm km\,s^{-1}}$ with $V_{\max}\simeq25.1\,{\rm km\,s^{-1}}$, up to a small stellar correction.

\textit{Physical interpretation.---} Why might the largest deficits occur in the most extended satellites? A low-concentration halo can host a large, dynamically cold stellar distribution \cite{amor}. Tidal heating can also expand the stellar distribution while reducing the enclosed mass. Via Lactea II already includes collisionless tides. A tidal explanation of the residual must address which orbital histories are selected at fixed luminosity, how baryons modify the response to those orbits, or how disequilibrium biases the inferred mass.

Both diffuse galaxies show evidence of tidal disturbance \cite{ji,lim}. Adopting the updated Crater II dispersion of $2.51\,{\rm km\,s^{-1}}$ \cite{lim} gives $S=94.0$--$96.6\%$. A velocity gradient and unbound stars can still compromise the equilibrium interpretation of the remaining dispersion. For these galaxies the entries in Table~\ref{objects} are kinematic proxies. Present distance alone gives little information about the maximum tidal field experienced at pericenter \cite{pace}.

Feedback can lower central densities before infall \cite{pont,read}. A baryonic host disk can then enhance stripping and change which satellites survive \cite{zol,brooks,webb}. Matched hydrodynamical and collisionless simulations \cite{apostle,wet} can test this sequence by measuring $S$ with the same estimator in both runs and comparing it at fixed pericenter and star formation history \cite{fill}. A continuous dependence on susceptibility to tides could appear stepped in a sparsely sampled population.

Long-range coherent magnetic fluctuations (LCMF) provide a different possible response to tidal disturbances \cite{he}. Fragmentation of a coherent region removes contributions from pairs spanning different fragments while preserving correlations within each fragment. The End Matter derives the resulting acceleration ratios and shows why a single equal split cannot account for the diffuse pair. The empirical fits use no magnetic parameters.

\textit{Observational tests.---} Two kinds of satellites can distinguish the competing interpretations. Satellites with densities between those of Sextans and Crater II can help determine whether the deficit approaches its extreme values abruptly or continuously. For galaxies as dense and extended as Fornax, the primary density and size fits predict deficits of 29\% and 57\%, respectively. A sample of such galaxies could separate the effects of density and size. Applying the cuts fixed here to an independent sample would test whether the stellar distribution predicts the magnitude of the too-big-to-fail discrepancy across hosts. The confirmation of discrete levels of gravitational deficit across independent satellite populations would provide a new avenue for distinguishing physical mechanisms that produce abrupt changes in gravitational strength from those predicting continuous variations.

\emph{Author contributions.---}Zhicheng He conceived the idea, performed the calculations, and wrote the manuscript. All coauthors contributed to the scientific discussions.

\emph{Acknowledgments.---}
Zhicheng He is supported by the National Natural Science Foundation of China (Grant Nos. 12633004, 12192220, 12192221), and the National SKA Program of China (No. 2025SKA0130100).

\clearpage
\begin{center}
\textbf{END MATTER}\\[4pt]
\textbf{Nonlocal stress-energy and its application to satellite galaxies}
\end{center}

\textit{Correlation-weighted stress-energy.---}We weight each unordered pair of physical degrees of freedom by its squared normalized correlation,
\begin{equation}
 T_{\mu\nu}^{\rm eff}(x)=
 \sum_{i\leq j} C^2(x_i,x_j)\,\mathcal T_{\mu\nu}(x;x_i,x_j).
 \label{weighted}
\end{equation}
The spacetime points $x_i$ and $x_j$ specify where the fluctuations at nodes $i$ and $j$ occur. Their dimensionless correlation coefficient is $C_{ij}\equiv C(x_i,x_j)$. We evaluate the effective stress-energy tensor at the spacetime point $x$, where it sources curvature. Both tensor indices are defined at $x$. For fixed $x_i,x_j$, the dependence of $\mathcal T_{\mu\nu}(x;x_i,x_j)$ on $x$ specifies the amplitude, tensor structure, and spatial distribution of the fully correlated pair response. Equation~(\ref{weighted}) applies to fields beyond magnetism.

\textit{General relativity as the local limit.---}For a real variable $q$ with nonzero variance, let $\delta q_i\equiv q(x_i)-\langle q(x_i)\rangle$. Then
\begin{equation}
 C(x_i,x_j)=\frac{\langle\delta q_i\delta q_j\rangle}
 {\sqrt{\langle(\delta q_i)^2\rangle\langle(\delta q_j)^2\rangle}}.
 \label{corr}
\end{equation}
By normalization, $C_{ii}=1$, independently of the fluctuation amplitude. Consequently, the diagonal stress-energy contribution is unchanged.
\begin{equation}
 C^2(x_i,x_i)\mathcal T_{\mu\nu}(x;x_i,x_i)
 =\mathcal T_{\mu\nu}(x;x_i,x_i).
\end{equation}
We identify the sum of the diagonal terms with the ordinary local stress-energy tensor, including all conventional matter and field contributions. Local contributions not associated with fluctuating variables are understood to carry unit weight. Equation~(\ref{weighted}) therefore separates naturally into
\begin{align}
 T_{\mu\nu}^{\rm eff}(x)&=T_{\mu\nu}^{\rm loc}(x)+T_{\mu\nu}^{\rm coh}(x),\\
 T_{\mu\nu}^{\rm loc}(x)&=\sum_i\mathcal T_{\mu\nu}(x;x_i,x_i),\\
 T_{\mu\nu}^{\rm coh}(x)&=\sum_{i<j}C^2(x_i,x_j)
 \mathcal T_{\mu\nu}(x;x_i,x_j). \label{cohstress}
\end{align}
The first term is the conventional local source. The second is the additional source associated with correlations between distinct sites. Crucially, in the absence of correlations between distinct sites ($C_{ij}=0$ for all $i\ne j$), every nonlocal contribution vanishes, $T_{\mu\nu}^{\rm coh}=0$, while the ordinary local source remains unchanged because $C_{ii}=1$. The proposed theory then reduces exactly to standard general relativity (GR). In standard general relativity, interactions can establish correlations between distant regions, but such correlations do not constitute an independent pairwise source of curvature beyond the conventional local stress-energy tensor. In the proposed extension, two systems with identical local stress-energy distributions can generate different gravitational fields if their off-diagonal correlations differ and the associated pair responses are nonzero.

The Cauchy--Schwarz inequality implies $0\leq C_{ij}^2\leq1$. The square is the lowest positive even integer power of the correlation coefficient that vanishes at zero correlation. It makes the source weight insensitive to the sign of the correlation. The quadratic dependence is a postulate, not a consequence of standard general relativity or a result inferred from the satellite data. The pair tensor is an independent response, not a second copy of either endpoint's local stress-energy.

\textit{Field equations and conservation.---}We retain the Einstein tensor and the usual gravitational coupling, extending only the source term.
\begin{equation}
 G_{\mu\nu}(x)+\Lambda g_{\mu\nu}(x)
 =\frac{8\pi G}{c^4}
 T_{\mu\nu}^{\rm eff}(x).
 \label{einstein}
\end{equation}
Because the contracted Bianchi identity requires $\nabla^\mu G_{\mu\nu}=0$, the total effective source must satisfy
\begin{equation}
 \nabla^\mu T_{\mu\nu}^{\rm eff}(x)=0.
\end{equation}
In the separately conserved formulation adopted here, we further impose
\begin{equation}
 \nabla^\mu T_{\mu\nu}^{\rm loc}(x)=0,\quad
 \nabla^\mu T_{\mu\nu}^{\rm coh}(x)=0.
 \label{separatecons}
\end{equation}
Separate conservation is an additional consistency condition, not a consequence of the correlation-squared weighting alone. It excludes direct net energy--momentum exchange between the two sectors. If decoherence reduces the positive coherent contribution enclosed within a satellite, the full conserved coherent tensor must account for the corresponding energy and momentum through fluxes, stresses, or redistribution within that sector. A covariant dynamical completion must specify causal propagation, comparison of degrees of freedom at separated sites, and a pair response satisfying Eq.~(\ref{separatecons}).

\textit{Magnetic coherence as a realization of the postulate.---}Long-range coherent magnetic fluctuations (LCMF), introduced to model the Milky Way rotation curve \cite{he}, provide a concrete phenomenological realization of Eq.~(\ref{weighted}). We take the physical nodes to be magnetized structures and identify $\delta q_i$ with a signed magnetic fluctuation $b_i(t)=b(t,\mathbf x_i)$ after subtraction of its local mean. In the quasistatic galaxy rest frame, we compare the same projected component over a common averaging interval. Equation~(\ref{corr}) then becomes
\begin{equation}
 \sigma_i^2=\langle b_i^2\rangle,\qquad
 C(x_i,x_j)=\frac{\langle b_i b_j\rangle}{\sigma_i\sigma_j}.
\end{equation}
Even stochastic magnetic fluctuations can be correlated across distinct regions. The relevant quantity is their covariance after removal of the ordered field, rather than the ordered field itself. The diagonal terms reproduce the ordinary local magnetic stress-energy, whereas the off-diagonal terms describe the proposed additional gravitational response to magnetic coherence. A loss of mutual correlations can therefore reduce the effective gravitational source without an equivalent reduction in the local magnetic fluctuation amplitudes. Whether the response enhances inward acceleration depends on the components and spatial distribution of the pair tensor.

\textit{Weak-field limit.---}For the quasistatic, pressureless limit of the magnetic pair source in a local orthonormal frame, take $\mathcal T_{\hat 0\hat 0}(x;x_i,x_j)=m_{ij}^{(0)}c^2 K_{ij}(\mathbf x)$ for distinct nodes. Then
\begin{align}
 \nabla^2\Phi_{\rm coh}&=4\pi G\rho_{\rm eq},\\
 \rho_{\rm eq}(\mathbf x)&=\sum_{i<j}m_{ij}^{(0)}
 C_{ij}^{\,2}K_{ij}(\mathbf x). \label{pairs}
\end{align}
Here $\mathbf x,\mathbf x_i,\mathbf x_j$ are the spatial positions at a common time in the galaxy frame. The kernel $K_{ij}(\mathbf x)\equiv K(\mathbf x;\mathbf x_i,\mathbf x_j)$ has units of inverse volume and integrates to unity. The mass scale $m_{ij}^{(0)}$ absorbs the fluctuation amplitudes, node weights, and coupling. We assume nonnegative masses and kernels for an attractive spherical contribution. In this limit the pair contribution to the enclosed mass is $m_{ij}^{(0)}C_{ij}^2$ times the fraction of its kernel inside the aperture. Thus pairs of equal correlation can contribute differently at $r_{1/2}$ if their spatial distributions differ.

\textit{Why the number of pairs matters.---}For $N$ distinct nodes there are $N(N-1)/2$ unordered pairs. Define the mean weighted number of partners per node by
\begin{equation}
 k_{\rm eff}=\frac{1}{N}\sum_i\sum_{j\ne i} C_{ij}^2.
\end{equation}
For equal $m_{ij}^{(0)}=m_0$, integration of Eq.~(\ref{pairs}) yields $M_{\rm eq}=m_0Nk_{\rm eff}/2$. Full coherence gives $k_{\rm eff}=N-1$. If correlations extend only a finite distance, adding more independent domains increases $N$ while leaving $k_{\rm eff}$ approximately fixed. In that regime the total source grows linearly with occupied volume at fixed node density. The count refers to physical structures, so subdividing a numerical grid cannot create additional clouds.

For nodes distributed nearly uniformly in three dimensions with number density $n$, take the mean pair weight at separation $s$ to be $w(s/\xi)$, with a fixed shape and finite integral. Away from boundaries,
\begin{equation}
 k_{\rm eff}\simeq 4\pi n\xi^3
 \int_0^\infty u^2 w(u)\,du,\qquad u=s/\xi .
\end{equation}
This cubic scaling requires many neighbors inside the correlation volume and $\xi$ smaller than the system size. For a thin layer of thickness $h\ll\xi$, the accessible volume scales as $h\xi^2$, as in the disk application \cite{he}. 

\textit{A single split of a coherent region.---}Suppose two parts of a satellite retain their internal magnetic correlations but lose their mutual coherence. This could occur if differential motion separates the two parts faster than magnetic disturbances can restore correlations across them. For example, a shorter coherence time $\tau_{\rm coh}$ would reduce the communication length $\xi=v_A\tau_{\rm coh}$ at fixed Alfv\'en speed $v_A$. If $\xi$ still spans each part but falls below their separation, the pairs connecting the parts could lose most of their weight together.

Consider one initially coherent region with $N=N_1+N_2$ physical nodes. For equal initial pair contributions inside the aperture, the loss of all $N_1N_2$ connecting pairs leaves a fraction
\begin{align}
 R&=\frac{N_1(N_1-1)+N_2(N_2-1)}{N(N-1)}\nonumber\\
  &=1-\frac{2N_1N_2}{N(N-1)}
  \simeq f^2+(1-f)^2 ,
\end{align}
where $f=N_1/N$ and the last expression holds for large $N$. An equal split removes about half the source. The same fraction survives if each of several equal-sized regions splits in half. The contrast therefore cannot distinguish one region splitting into two from two splitting into four.

\textit{Comparison with the plateaus.---}The quantity to compare with $R$ is the retained acceleration fraction $F=1-S$ in Eq.~(\ref{ratio}). Suppose LCMF supplies all the acceleration in excess of the stellar contribution, and the unsplit source relative to the matched CDM acceleration is the same in both groups. Taking the high-density group as the unsplit reference gives
\begin{equation}
 R_{\rm req}=\frac{1-S_{\rm L}}{1-S_{\rm H}}
 \simeq\frac{0.407}{0.706}\simeq0.58 .
\end{equation}
An equal split gives $S_{\rm L}\simeq0.647$. A partition into fractions 0.7 and 0.3 yields $R\simeq0.58$. This example uses the measured contrast to infer a partition. Other partitions with unequal weights or residual cross correlations could give the same result.

\textit{Further fragmentation.---}For fragments with node fractions $f_a=N_a/N$ and negligible mutual correlations,
\begin{equation}
 R=\frac{\sum_a N_a(N_a-1)}{N(N-1)}
 \simeq\sum_a f_a^2 .
\end{equation}
After $n$ equal binary divisions, $R\simeq2^{-n}$ while each fragment still contains many nodes. For the adopted ranks the pair implies $R\simeq0.10$--$0.14$ relative to the dense group. Two equal divisions give $S\simeq82.3\%$, within the Antlia II bounds. Four give $95.6\%$, within the Crater II bounds. These correspondences are illustrative. Unequal fragment sizes and residual correlations can produce a continuum of ratios.

The comparison concerns different galaxies. To predict a threshold, a model must connect the coherence length to stellar structure and explain when correlations fail across regions and subsequently within them. The low neutral gas content \cite{hi} makes the survival of magnetized sites a central requirement. A past gas-rich phase alone cannot supply the present pair source.
\end{document}